\documentclass[%
 reprint,
 superscriptaddress,
 amsmath,amssymb,
 aps,
 prl,
]{revtex4-2}

\usepackage{siunitx}
\usepackage{chemformula}
\usepackage{amsmath}
\usepackage{amssymb}
\usepackage{graphicx}
\usepackage{hyperref}
\usepackage{verbatim}
\usepackage{lipsum}
\usepackage{svg}
\usepackage[normalem]{ulem}
\newcommand{\mr}[1]{\mathrm{#1}}

\newcommand{\Fref}[1]{Figure~\ref{fig:#1}}
\newcommand{\fref}[1]{Fig.~\ref{fig:#1}}

\newcommand{\Cref}[1]{Chapter~\ref{chap:#1}}
\newcommand{\cref}[1]{Ch.~\ref{chap:#1}}

\renewcommand{\eth}[0]{Department of Materials, ETH Z{\"u}rich, 8093 Z{\"u}rich, Switzerland}

\begin{document}

\preprint{}

\title{High-Harmonic Electrically Driven Spin Resonance by Quantum Spin Torques}

\author{Richard Schlitz}
\thanks{These authors contributed equally to this work}
\affiliation{\eth}
\affiliation{Department of Physics, University of Konstanz, 78457 Konstanz, Germany}
\author{Stepan Kovarik}%
\thanks{These authors contributed equally to this work}
\thanks{Present Address: nanotech@surfaces Laboratory, Empa - Swiss Federal Laboratories for Materials Science and Technology, 8600 Dübendorf, Switzerland}
\affiliation{\eth}
\author{Jose Reina-G{\'{a}}lvez}
\thanks{These authors contributed equally to this work}%\email{galvez.jose@qns.science}
\affiliation{Department of Physics, University of Konstanz, 78457 Konstanz, Germany}
\affiliation{Center for Quantum Nanoscience, Institute for Basic Science (IBS), Seoul 03760, Korea}
\affiliation{Ewha Womans University, Seoul 03760, Korea}
\author{Aishwarya Vishwakarma}%
\affiliation{\eth}
\author{Dominic Ruckert}%
\affiliation{\eth}
\author{Nicol{\'a}s Lorente}
\affiliation{Centro de F{\'{i}}sica de Materiales
        CFM/MPC (CSIC-UPV/EHU),  20018 Donostia-San Sebasti\'an, Spain}
\affiliation{Donostia International Physics Center (DIPC),  20018 Donostia-San Sebasti\'an, Spain}
\author{Christoph Wolf}
\affiliation{Center for Quantum Nanoscience, Institute for Basic Science (IBS), Seoul 03760, Korea}
\affiliation{Ewha Womans University, Seoul 03760, Korea}
\author{Pietro Gambardella}%
\email{pietro.gambardella@mat.ethz.ch}
\affiliation{\eth}
\author{Sebastian Stepanow}%
\email{sebastian.stepanow@mat.ethz.ch}
\affiliation{\eth}

\date{\today}

\begin{abstract}
Nonlinear driving of electron spin resonance (ESR) is key to frequency mixing and up-conversion processes involving spin dynamics. Here, we demonstrate second- and third-harmonic driving of a single spin in a pentacene molecule using a radio-frequency electric field in a scanning tunneling microscope. High harmonic resonances in the tunneling current appear when the system is driven at integer fractions of the Larmor frequency, reaching amplitudes up to 20\% of the linear response. Unlike multi-photon high harmonic generation found in quantum dots, our results are explained by the time-dependent modulation of the tunneling barrier and spin-dependent tunneling, which introduce transport nonlinearities in the presence of spin-polarized currents.
This work establishes spin torque mediated by electron transport as a novel mechanism in nonlinear ESR that is applicable to both molecules and quantum dots.
\end{abstract}

\maketitle

Nonlinear spin dynamics is gaining increasing attention in the study of quantum matter, allowing access to coherent spin behavior beyond the linear-response regime~\cite{li_perspective_2022}. The resulting high-harmonic response of spins driven by intense electromagnetic fields provides insight into the symmetry, interactions, and ultrafast dynamics of magnetic systems~\cite{baierl_nonlinear_2016, baierl_terahertz-driven_2016, kirilyuk_ultrafast_2010}. Beyond field-driven dynamics, nonlinear behavior can also be generated by periodic injection of spin currents in ferromagnetic materials, as demonstrated in spin-torque oscillators~\cite{slavin_nonlinear_2009,chen_spin-torque_2016}. 
From a technological perspective, nonlinear spin dynamics can be harnessed for frequency multiplication, mixing, and logic operations in magnonic devices~\cite{mahmoud_introduction_2020,koerner_frequency_2022}, neuromorphic computing~\cite{torrejon_neuromorphic_2017}, and THz-frequency sources~\cite{zhang_generation_2023}. Moreover, high-harmonic generation (HHG) enables a system to respond at integer multiples of the driving frequency through the absorption of multiple quanta from the applied field [\fref{f1}(a)], extending the range of accessible frequencies in spin resonance spectroscopy~\cite{krzystek_tunable-frequency_2006} and quantum sensors~\cite{meinelHeterodyneSensingMicrowaves2021}. However, efficient HHG requires pronounced nonlinearities to effectively drive the system’s dynamics.

In bulk magnetic systems, nonlinear spin responses typically arise from collective interactions among many coupled magnetic moments. Such cooperative effects are absent in single-spin systems. Nevertheless, HHG occurs at the level of individual spins, as demonstrated, e.g., in electric-field–driven electron spin resonance (ESR) in semiconductor quantum dots~\cite{de_electric-field_2009, nowak_resonant_2012, stufler_two-photon_2006, szechenyi_maximal_2014, romhanyi_subharmonic_2015}. 
In this context, HHG [\fref{f1}(a)] can originate from distinct mechanisms: (i) genuine multiphoton transitions involving virtual intermediate states~\cite{huang_theory_2026, machnikowski_theory_2008, stufler_two-photon_2006}; (ii) nonlinear system responses generating higher harmonics of the driving field, for example, due to anharmonic motion in inhomogeneous hyperfine environments~\cite{Gossard_2009}, magnetic field gradients~\cite{scarlino_second-harmonic_2015}, or spin–orbit coupling~\cite{Kouwenhoven_2012}; and (iii) strongly driven dynamical processes such as Landau–Zener interference near avoided crossings~\cite{Petta_2014}.
Additionally, theory predicts that HHG can also emerge from single-photon excitation combined with intrinsic nonlinearities in electron and spin transport~\cite{jauho_wingreen_prb_1994, reina-galvez_many-body_2023, ruckert_coherent_2026} [\fref{f1}(b)]. This mechanism relies solely on the intrinsic nonlinearity of the transport process itself and does not require strong driving fields or long coherence times, thereby providing a distinct route to frequency upconversion at the single-spin level.

Scanning tunneling microscopy (STM) provides a versatile platform for accessing single-spin dynamics via electron transport. Spin-polarized tunneling currents can drive atoms and molecules into highly excited spin states~\cite{Heinrich_Gupta_science_2004, loth_controlling_2010, khajetoorians_current-driven_2013}, while ESR-STM~\cite{baumann_electron_2015, zhang_electron_2022, kawaguchi_spatially_2023, kovarik_spin_2024, Huang2025} enables microwave spin spectroscopy with atomic-scale resolution. Second-harmonic driving in ESR-STM has been predicted to arise from nonlinear adsorbate motion in the strong electric field beneath the tip~\cite{seifert_longitudinal_2020}. Alternative mechanisms, in analogy to mesoscopic spin-torque oscillators~\cite{chen_spin-torque_2016}, may instead rely on current-induced spin torques. However, current-driven HHG in quantized spin systems remains to be demonstrated.

\begin{figure}
\includegraphics{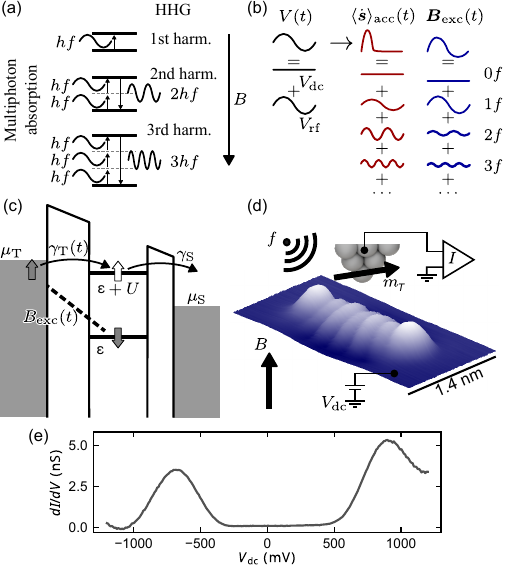}
\caption{\label{fig:f1} 
(a) Schematic of higher-harmonic generation processes, where a transition is driven by multi-photon absorption at the driving frequency $f$ or a direct transition at an excitation frequency of $nf$ ($n=2,3,\ldots$). 
(b) The bias $V(t)=V_\mr{dc}+V_\mr{rf}(t)$, shown over one period $1/f$, generates both a time-dependent spin-accumulation rate $\langle\dot{\boldsymbol{s}}\rangle_\mr{acc}(t)$ (damping-like torque), and an exchange field $\boldsymbol{B}_\mr{exc}(t)$ (field-like torque)~\cite{SM}. Their nonlinear bias dependence produces higher harmonics at multiples of the excitation frequency $f$.
(c) Schematic of the energy levels at $\varepsilon$ (SOMO) and $\varepsilon+U$ (SUMO) coupled to a spin-polarized tip (left) and a substrate (right). The coupling $\gamma_\mr{T}$ to the tip results in spin-dependent tunneling through the molecular states and $\boldsymbol{B}_\mr{exc}$ acting on the localized spin.
(d) Constant current STM image of pentacene on two monolayers of MgO/Ag(001) with sketch of the STM tip with magnetic moment , rf antenna, and applied magnetic field $B$ along the surface normal.
(e) $\mathrm{d}I/\mathrm{d}V$ spectrum acquired on pentacene with feedback opened at $I = 250\,$pA and $V_\mathrm{dc} = 1.2\,$V.}
\end{figure}

In this work, we show that spin torques driven by radio-frequency (rf) modulation of the voltage bias and the injection of spin-polarized electrons from an STM tip into a molecular quantum dot [\fref{f1}(c)] provide highly efficient HHG. 
We report second- and third-harmonic ESR of individual pentacene molecules. By analyzing their dependence on driving power, tip position, and bias voltage, we identify contributions from both field-like and damping-like spin torque, indicating spin torque as the dominant HHG mechanism in systems with discrete electronic states. Comparison with a single orbital Anderson impurity model including tunneling barrier modulation to a ferromagnetic lead~\cite{J_Reina_Galvez_2021, reina-galvez_many-body_2023} highlights the role of nonlinear transport in HHG. 
Our results show that higher harmonics are an intrinsic consequence of the periodically modulated electrode–spin coupling, rather than higher‑order photon excitation processes, providing a route to manipulating spin dynamics in atomic-scale quantum systems via electron transport.

\begin{figure}
\includegraphics[width=\columnwidth]{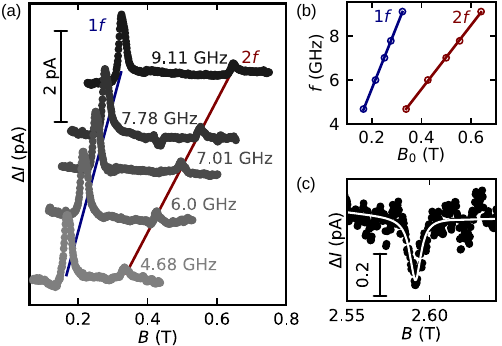}
\caption{\label{fig:f2} 
(a) ESR spectra showing first and second harmonic resonances recorded at indicated frequencies with $I = 150$~pA, $V_\mr{dc}=-450$~mV, $V_\mr{rf} \approx 260$~mV. 
(b) Resonance fields $B_0$ of the first and second harmonic ESR peaks.
(c) Second-harmonic ESR enables spin resonance at $B=2.59$~T, where first-harmonic resonance is beyond the bandwidth of the experimental setup. Spectrum recorded at $f=36.3$~GHz, $I=100$~pA, $V_\mr{dc} = 650$~mV and $V_\mr{rf} \approx 230$~mV.}
\end{figure}

We study pentacene molecules adsorbed on a two-monolayer MgO film on Ag(001) in a low-temperature STM at 4.5~K as illustrated in~\fref{f1}(d). We measure the tunneling current $I$ as a function of dc bias voltage $V_\mr{dc}$ applied between the sample and a magnetic tip, which provides spin-polarized contrast. Additionally, we apply an rf voltage $V_\mr{rf}$ to a wire antenna capacitively coupled to the tip, generating an electric field within the tunneling junction.
Further details on sample preparation, tip conditioning, and experimental setup are given in Refs.~\cite{SM,seifert_single-atom_2020, kovarik_spin_2024}.
Pentacene on MgO acquires an extra electron from the Ag substrate, resulting in a singly occupied molecular orbital (SOMO) with spin 1/2 and a magnetic moment of 1~$\mu_\mr{B}$~\cite{hollerer_charge_2017, kovarik_spin_2024}. 
The differential conductance as a function of $V_\mr{dc}$ [\fref{f1}(e)] exhibits two characteristic peaks corresponding to the SOMO at energy $\varepsilon$ and the singly unoccupied molecular orbital (SUMO) at energy $\varepsilon + U$~[\fref{f1}(c)].

Recent experiments on pentacene have identified two distinct regimes of ESR driving~\cite{kovarik_spin_2024}. Virtual charge fluctuations between the spin-polarized tip and the molecular orbitals give rise to an effective exchange interaction~\cite{Braun_Konig_prb_2004,Hanle_effect_jan_martinek_2023}, whose direction is set by the tip magnetic moment $\boldsymbol{m}_\mr{T} = m_\mr{T}\,\hat{\boldsymbol{n}}_\mr{T}$, while its magnitude depends on the tunnel coupling $\gamma_\mr{T}$ and on the energetic alignment between the tip electrochemical potential $\mu_\mr{T}$ and the molecular orbitals [\fref{f1}(c)]. The applied bias $V_\mr{dc}+V_\mr{rf}(t)$ controls this energetic alignment, while $V_\mr{rf}(t)$ also modulates the tunnel coupling $\gamma_\mr{T}$. At low dc bias, electrons cannot tunnel directly into the molecular orbitals, placing the system in the Coulomb blockade regime, where cotunneling processes dominate transport. Here, $V_\mr{rf}$ periodically modulates $\gamma_\mr{T}$ and thus $B_\mr{exc}$. Acting as an effective magnetic field, $B_\mr{exc}$ exerts a time-dependent field-like torque that causes precession about $\hat{\boldsymbol{n}}_\mr{T}$.
Analogous to conventional ESR, this torque drives the pentacene spin into resonance when the rf frequency matches the Larmor frequency $f=g \mu_\mr{B} B_{0}/h$, where $g$ is the electron g-factor, $\mu_\mr{B}$ the Bohr magneton, $B_{0}$ the resonance magnetic field, and $h$ the Planck constant. At higher dc bias, direct tunneling into the SOMO or SUMO becomes allowed. In this sequential tunneling regime, the repeated transfer of spin-polarized electrons generates a spin-accumulation rate along $\hat{\boldsymbol{n}}_\mr{T}$. In contrast to the field-like torque, this damping-like torque is dissipative, driving the spin toward a nonequilibrium steady state determined by the tip polarization, the total magnetic field, and the bias-dependent tunneling rates. Modulated by $V_\mr{rf}$, this torque enables efficient ESR excitation independent of the thermal population of the resonating states. 
Since both torques are modulated by the rf bias and can be selected by the dc bias, pentacene is well suited to explore higher-harmonic spin dynamics driven by electron transport.

To observe ESR at multiples of the rf frequency, we position the tip on the molecule and sweep the magnetic field $B$ while detecting the rf-induced change in the direct current, $\Delta I(B)$, using amplitude modulation of the rf voltage and lock-in detection.
In the data shown in~\fref{f2}(a) we identify two resonance features at fields $B_0^{(1)}$ and $B_0^{(2)}$, which shift according to the resonance condition $n f = g \mu_\mr{B} B_\mr{eff}/h$, where $n=1,2$ and $B_\mr{eff} = B_0^{(n)} + B_\mr{tip}$ is the sum of the external and tip magnetic fields. 
This observation demonstrates second-harmonic driving of the pentacene spin at half the Larmor frequency, in addition to the expected first-harmonic ESR. 
The slopes of the first- and second-harmonic resonance frequencies [\fref{f2}(b)] correspond to $r^{nf}=f/B_\mr{eff}^{(n)}$ ratios of $r^{1f} = 28.3\pm0.3$~GHz/T and $r^{2f} = 14.5\pm0.2$~GHz/T, respectively.
From the linear fits, we extract $B_\mr{tip} = -2 \pm 2$~mT for the first harmonic and $-16 \pm 6$~mT for the second-harmonic signal. 
The difference in $B_\mr{tip}$ between the two harmonics is ascribed to field-induced changes in the magnetization of the tip, since the two resonances occur in different field ranges~\cite{seifert_accurate_2021, SM}. 
To demonstrate that second-harmonic driving extends the accessible frequency range, we performed ESR measurements at $B\approx 2.6$~T [\fref{f2}(c)], corresponding to a Larmor frequency of $72.6$~GHz. 
This excitation frequency exceeds the bandwidth of our setup $(f < 40$~GHz~\cite{seifert_single-atom_2020}), highlighting the potential of second-harmonic driving for high-frequency spin manipulation.

\begin{figure}%[h!]
\includegraphics[width=\columnwidth]{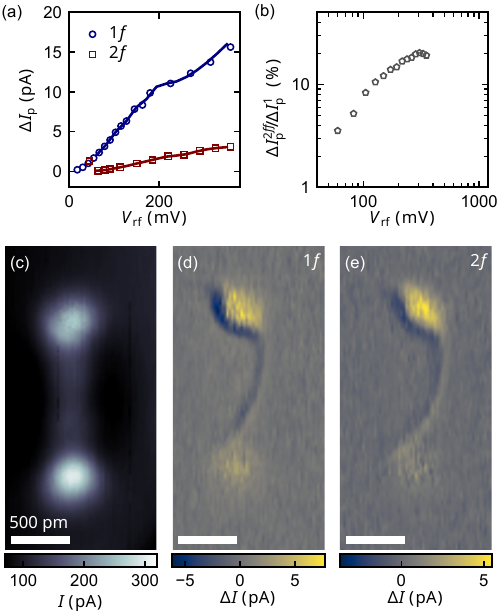}
\caption{\label{fig:f3} 
(a) Peak amplitude $\Delta I_\mr{p}$ of the  first- and second-harmonic ESR signals. Solid lines represent interpolated values. 
(b) Ratio of the second-to-first harmonic peak amplitudes. All spectra were acquired at $f=18.3$~GHz, $I=160$~pA, $V_\mr{dc} = 650$~mV.
(c) Constant-height current map of pentacene, obtained after opening the feedback loop at the highest topographic feature of the molecule ($I=250$~pA at $V_\mr{dc}=650$~mV).
(d,e) ESR signals recorded simultaneously with the current map at $f=18.257$~GHz and $f=9.13$~GHz, respectively, with $V_\mr{rf} \approx 215$~mV and $B=636.3$~mT.}
\end{figure}

Next, we test whether the second-harmonic driving arises from a nonlinear process by examining the dependence of the signal amplitude on $V_\mr{rf}$ for the first- and second-harmonic ESR peaks.
To extract the ESR peak amplitudes, we fit a symmetric and an antisymmetric Lorentzian~\cite{SM} with respective amplitudes $\Delta I_\mr{s}$ and $\Delta I_\mr{a}$, then compute the total peak amplitude as $\Delta I_\mr{p} = \sqrt{\Delta I_\mr{s}^2 + \Delta I_\mr{a}^2}$.
The resulting $\Delta I_\mathrm{p}(V_\mr{rf})$ is shown in~\fref{f3}(a) (see all components in~\cite{SM}).
We observe that, while the first-harmonic signal remains larger for all $V_\mr{rf}$, the ratio $\Delta I_\mathrm{p}^{2f}/\Delta I_\mathrm{p}^{1f}$ increases rapidly with $V_\mr{rf}$ [see~\fref{f3}(b)].
Since HHG originates from nonlinear processes, the higher harmonics scale with a higher power of the driving strength compared to the first harmonic, in line with our observation.
Notably, the second-harmonic response reaches up to $20$~\% of the linear response, which is comparable to the second-harmonic driving in quantum dots~\cite{scarlino_second-harmonic_2015}.

In principle, different processes can lead to nonlinear spin resonance. A possible source of nonlinearity is a piezoelectric motion of the pentacene molecule induced by the rf electric field~\cite{seifert_longitudinal_2020,lado_exchange_2017}, which can produce higher harmonic magnetic field components due to the inhomogeneous $B_\mr{tip}$ or an anharmonic binding potential.
However, estimates suggest that piezoelectric displacements of several tens of picometers would be required to account for the observed second harmonic signal, which are approximately 100 times larger than the electric field-induced displacements of atoms in an STM junction calculated by density functional theory~\cite{seifert_longitudinal_2020, SM}.
To further exclude contributions from a spatially inhomogeneous oscillation, we map the first- and second-harmonic ESR signals at constant height [\fref{f3}(c-e)]. Both harmonics exhibit similar resonant slices at all magnetic fields investigated~\cite{SM}. A nonlinearity arising from a spatially varying degree of freedom, such as a modulation of the junction geometry, would generally depend on the tip position and thus produce different maps for the two harmonics. 
The similar maps therefore indicate a common origin of both harmonics. Together with the unrealistically large piezoelectric displacements required, this argues against a mechanical origin of the nonlinearity and points to the electron transport itself, which we examine next through the bias dependence.

\begin{figure}
    \centering
    \includegraphics[width=\columnwidth]{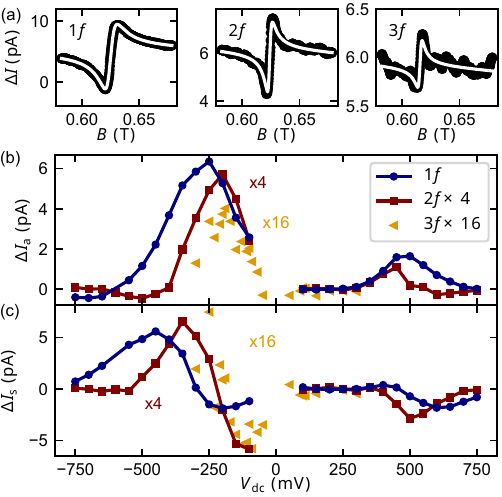}
    \caption{(a) ESR spectra for the first three harmonics measured at $V_\mr{dc} = -200$~mV. (b,c) Amplitudes (b) $\Delta I_\mr{a}$ and (c) $\Delta I_\mr{s}$ extracted from ESR spectra measured at different $V_\mr{dc}$ for the first, second, and third harmonic signals.
    The corresponding ESR spectra~\cite{SM} were acquired at $I=50$~pA, $V_\mr{rf} \approx 180$~mV, $f=18.22$~GHz, $9.11$~GHz and $6.00$~GHz for the first, second and third harmonic, respectively. For better visibility, the second and third harmonic signals have been multiplied by 4 and 16, respectively.
    }
    \label{fig:f4}
\end{figure}

The bias dependence of ESR-STM signals provides a means to distinguish between different driving mechanisms~\cite{kot_electric_2023, kovarik_spin_2024}.
We thus examine the variation of $\Delta I_\mr{a}$ and $\Delta I_\mr{s}$ with $V_\mr{dc}$ up to the third harmonic resonance, as shown in~\fref{f4}.
All three harmonics are well resolved in our ESR spectra, as exemplarily shown in~\fref{f4}(a). 
All spectra were acquired over the same magnetic field range by adjusting the excitation frequency, thereby minimizing field-related effects such as changes in tip magnetization between the harmonics~\cite{seifert_accurate_2021}.
The bias-dependent amplitudes of all three harmonics exhibit a similar trend, with the strongest signals for both antisymmetric [\fref{f4}(b)] and symmetric [\fref{f4}(c)] lineshape components occurring at the onset of the SOMO and SUMO energy levels [see~\fref{f1}(e)]. 

The observed shift of the higher-harmonic amplitudes toward lower absolute bias arises from the retraction of the tip at higher bias, which weakens the tip–molecule coupling and thus reduces the effective driving strength. Owing to their nonlinear dependence on the drive amplitude, the higher harmonics are more strongly affected, leading to an apparent shift of their amplitude maxima to lower biases.
Additionally, for all harmonics, the symmetric signal component reverses sign at negative bias [\fref{f4}(c)]. This behavior is a hallmark of the transition from a field-driven ESR in the Coulomb blockade regime at low $|V_\mr{dc}|$, to a damping-like spin torque-driven ESR in the sequential tunneling regime, which is enabled by direct electron transport through the molecular orbitals as $V_\mr{dc}$ approaches the SOMO and SUMO energy levels~\cite{kovarik_spin_2024}.

Overall, since all harmonics exhibit a similar bias-dependence, we conclude that they are excited by the same mechanism: at low bias, ESR is driven by an oscillating magnetic exchange field, i.e., by a field-like torque, whereas at higher bias the dissipative spin transfer torque dominates the resonant spin dynamics. 
Hence, both torque components can generate higher harmonic signals.

\begin{figure}
    \centering
    \includegraphics{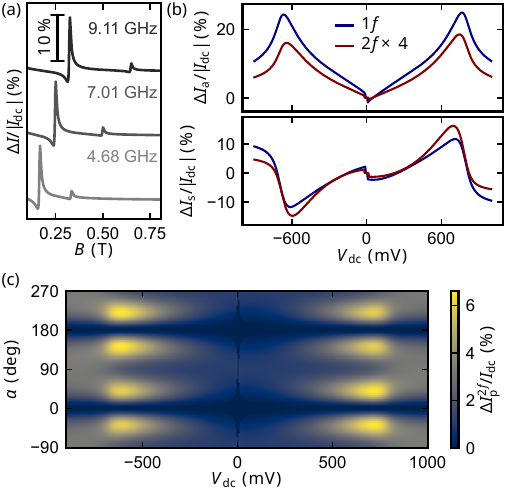}
    \caption{  \label{fig:f5}
    (a) Simulated ESR signals at different frequencies for $V_\mr{dc} = -900$~mV.
    (b) Amplitudes $\Delta I_\mr{a}/|I_\mr{dc}|$ and $\Delta I_\mathrm{s}/|I_\mr{dc}|$ of the simulated ESR signals as a function of $V_\mr{dc}$ for the same parameters.
    (c) Amplitude ratio $\Delta I_\mr{p}^{2f}/I_\mr{dc}$ as a function of bias voltage and the angle $\alpha$ between the tip magnetization and the external magnetic field. 
    Simulation parameters are provided in~\cite{SM}. Normalized ESR signals at very low dc bias diverge due to the extremely small dc current and are therefore omitted.
    }
\end{figure}

To test whether the observed higher harmonic ESR signals originate from damping- and field-like spin torques, we employed a transport model based on the quantum master equation approach~\cite{J_Reina_Galvez_2021, reina-galvez_many-body_2023, reinagalvez2025contrasting, schoen-94, koenig-96-1,koenig-96-2, spletts-06, Esposito_Galperin_prb_2009, cava-09, mcmillan_image_2020, Bibek_Bhandari_2021_nonequilibrium}. 
This model is described by a single-orbital Anderson Hamiltonian where the SOMO and SUMO levels of the molecule are located at energies $\varepsilon$ and $\varepsilon + U$, respectively, with $U$ being the on–site Coulomb repulsion energy [\fref{f1}(c)].
The molecule states are coupled via direct hopping to two metallic electrodes biased by an applied voltage $V_\mathrm{dc}$ [\fref{f1}(c)].
Transport through the molecule occurs sequentially, i.e., electrons hop in and out of the molecule with a given tunneling rate. 
In the Coulomb blockade regime, $\varepsilon < eV_\mathrm{dc} < \varepsilon+U$, the current arises from tunneling through the tails of the SOMO and SUMO resonances, which have a finite electronic lifetime.

To account for the rf bias voltage, which oscillates sinusoidally at frequency $f$, we assume that the hopping amplitude to the tip varies linearly with the rf drive~\cite{J_Reina_Galvez_2019, J_Reina_Galvez_2021, reina-galvez_many-body_2023, reinagalvez2025contrasting},
\begin{equation}
\gamma_{\mathrm{T}\sigma}(t)= \gamma_{\mathrm{T}\sigma}^0 \left(1+A_\mr{T}\cos(2\pi f t)\right)^2,
\label{hopping_simple}
\end{equation}
where $\gamma_{\mathrm{T}\sigma}^0$ denotes the spin-dependent static coupling strength and $A_\mr{T}$ is proportional to the rf amplitude~\cite{SM,J_Reina_Galvez_2019}.
Consequently, when the tip has a finite spin polarization $P_\mr{T}$, $\gamma_{\mr{T}\sigma}(t)$ gives rise to two contributions: a spin-accumulation rate $\langle \dot{\mathbf{s}}\rangle_{\rm acc}(t) \propto \gamma_\mr{T}(t) P_\mr{T}\,\hat{\boldsymbol{n}}_\mr{T}$, which constitutes the damping-like torque~\cite{Braun_Konig_prb_2004, SM}, and a time-dependent exchange field
\begin{equation}
  g\mu_\text{B}\mathbf{B}_\text{exc}(t)
  =  \frac{1}{2\pi}\left[\gamma_\mr{T}(t)P_\mr{T} \ln\left| \frac{eV_\text{dc}-\varepsilon-U}{eV_\text{dc}-\varepsilon}\right|  \right] \hat{\boldsymbol{n}}_\mr{T},
  \label{eq:exchB}
\end{equation}
which causes the field-like torque~[\fref{f1}(b)].
Here, $\gamma_\mr{T}(t)$ is the spin-summed tunnel coupling. Both the spin-accumulation rate and the exchange field are directed along $\hat{\boldsymbol{n}}_\mr{T}$.

Thus, in this model the spin-accumulation rate originates from the real, dissipative part of the tunneling rates and is associated with sequential charge transfer, whereas the exchange field arises from their imaginary, coherent part and renormalizes the spin Hamiltonian~\cite{SM}.
Because Eq.~(\ref{hopping_simple}) contains first- and second-harmonic terms, both torque components can induce ESR at $1f$ and $2f$.

\Fref{f5}(a) presents the simulated ESR spectra at different frequencies for the model parameters provided in Ref.~\onlinecite{SM}. The simulations show good qualitative agreement with the experimental data in~\fref{f2}(a), reproducing the linear dependence of each harmonic on frequency and the large second-harmonic peak amplitude.  
The presence of second-harmonic ESR peaks shows that spin-polarized transport alone can induce both first- and second-harmonic driving. 
The simulations do not reproduce the third-harmonic peak. Since the Floquet treatment includes nonlinear mixing in the spin dynamics, this indicates that the third harmonic arises from junction nonlinearities beyond Eq.~(\ref{hopping_simple}), such as higher-order terms in the bias modulation of $\gamma_\mathrm{T}(t)$ or the rf modulation of the level alignment neglected here~\cite{SM}.

The simulated bias dependence of the peak amplitude, maintaining a fixed hopping rate, in~\fref{f5}(b) also captures the general trend of the experimental data.
To emulate constant current measurements, the peak amplitudes are normalized to the dc current at each bias.
The second-harmonic signal emerges less rapidly in the simulations than in the experiments. This feature is due to the current flowing uniquely through the tails of the molecular states, whereas in the experiment, electrons can also directly tunnel into the substrate at low bias.
Despite these differences, the model reproduces the sign change of the symmetric peak amplitude for both harmonics when approaching the SOMO and SUMO.
This observation indicates that both field-like and damping-like torques are active for both harmonics, in line with their common origin as transport features. 

Finally, the model predicts a pronounced dependence of the HHG efficiency on the angle $\alpha$ between the applied field and the tip magnetization [\fref{f5}(c)]. As for the first harmonic, the second-harmonic driving vanishes when the field is parallel to $\hat{\boldsymbol{n}}_\mathrm{T}$, and it is maximal at intermediate angles, where the driving (perpendicular component of $\hat{\boldsymbol{n}}_\mathrm{T}$) and the detection (parallel component) are simultaneously large~\cite{JK_vector_field_2021, reinagalvez2025contrasting}. The largest normalized amplitude, about 6\% of $|I_\mr{dc}|$, occurs at $\alpha \approx 140^{\circ}$ and $V_\mathrm{dc} = -650$~mV~\cite{SM}. Testing these predictions requires a vector magnet, as demonstrated for ESR-STM on single atoms~\cite{JK_vector_field_2021}, together with a field-stable tip magnetization, e.g., via exchange bias to an antiferromagnetic tip~\cite{Steinbrecher_Weerdenburg_2020}.

In summary, we have demonstrated high-harmonic ESR in a single-spin molecule revealing strong nonlinearity and efficient frequency upconversion in spin-polarized electron tunneling. Bias-dependent ESR signals indicate that both first- and higher-harmonic responses are driven by field-like and damping-like spin torques due to modulated electron hopping rates. This interpretation is supported by comparison with a quantum transport model, which incorporates time-dependent tunnel coupling between the molecular electronic states, the substrate, and the spin-polarized tip.
In contrast to spin-torque nano-oscillators, where higher harmonics can arise from both the nonlinear magnetization trajectory and its magnetoresistive detection~\cite{kiselev_microwave_2003, quinsat_linewidth_2012}, single-spin junctions isolate the nonlinearity intrinsic to spin-dependent tunneling.
Spin-torque–driven HHG and potentially frequency mixing with multiple tones are expected to be broadly applicable to other quantum systems, including quantum dots, break junctions, and single-molecule transistors, provided that coupling to spin-polarized electrodes dominates the system dynamics.

\begin{acknowledgments}
S.S. acknowledges financial support by the Swiss National Science Foundation (SNSF) via project no.~CRSII5\_205987 and support by an ETH Research Grant, project no.~ETH-45~20-2. 
J.R.-G. and C.W. acknowledge financial support by the Institute for Basic Science (IBS-R027-D1). J.R.-G. thanks Hong T. Bui for fruitful discussions and support from the German Research Foundation [Deutsche Forschungsgemeinschaft (DFG)] under Projects No.~450396347.
N.L. thanks projects PID2021-127917NB-I00 by MCIN/AEI/10.13039/501100011033, QUAN-000021-01 by Gipuzkoa Provincial Council, IT-1527-22 by Basque Government, 202260I187 by CSIC, ESiM project 101046364 by EU. R.S. acknowledges funding by the Deutsche Forschungsgemeinschaft (DFG, German Research Foundation) – project numbers 425217212. 

\end{acknowledgments}

\bibliography{cleaned_arxiv}

\clearpage

\end{document}